\documentclass[fleqn,usenatbib, usenames,dvipsnames]{mnras}
\usepackage{newtxtext,newtxmath}
\usepackage[T1]{fontenc}
\DeclareRobustCommand{\VAN}[3]{#2}
\let\VANthebibliography\thebibliography
\def\thebibliography{\DeclareRobustCommand{\VAN}[3]{##3}\VANthebibliography}
\usepackage{graphicx}	
\usepackage{amsmath}	
\usepackage{xcolor}
\usepackage{soul}
\usepackage{lscape}
\usepackage{adjustbox} 
\usepackage{upgreek}

\title[Radio sources and birefringence]{Standard Crosses (+) and tracks (=): using jet-powered radio sources to constrain Cosmic Birefringence}
\author[Jackson et al ]{Neal  Jackson$^1$\thanks{email: nealjackson10@gmail.com}, Richard A. Battye$^1$, Adam J. Moss$^2$, Ian W.A. Browne$^1$\\
$^{1}$Jodrell Bank Centre for Astrophysics, Department of Physics and Astronomy, University of Manchester, Oxford Rd, Manchester M13 9PL, United Kingdom\\
$^{2}$School of Physics and Astronomy, University of Nottingham,
Nottingham NG7 2RD, United Kingdom\\
}
\date{Accepted [date]. Received [date]; in original form [date]}
\pubyear{2015}

\begin{document}
\label{firstpage}
\pagerange{\pageref{firstpage}--\pageref{lastpage}}
\maketitle

\begin{abstract}
We discuss statistical approaches for constraining cosmic birefringence (CB) using jet-powered radio sources, an approach that is independent of that using the polarization of the cosmic microwave background. We find a strong correlation between structural and polarization position angles of radio sources measured over a wide range of  angular resolutions. There are three populations of components in sources: standard crosses (+), where the polarization $E$-vector is perpendicular to the jet axis; standard tracks (=), where the polarization is parallel to the jet axis; and those with no apparent correlation. The first two populations can be used to constrain parity-violating propagation effects such as CB; the latter acts as a noise background. These correlations exist in  combinations of publicly available data from the RFC, CLASS, NVSS, FIRST and SPICE-RACS surveys. The strongest constraints are obtained from the SPICE-RACS sample, comprising 251,806 polarized components associated with 136,191 radio sources, for which we obtain a mean rotation  $\mu_\beta=(-0.15\pm0.20)^\circ$, optimizable to $\mu_\beta=(0.09\pm0.16)^\circ$ using a signal-to-noise weight; the quoted uncertainty is statistical. Although systematic calibration uncertainties remain, the statistical precision is now approaching that of the CMB measurements. Using the redshifts available for $\sim$19\% of the sources, we investigate implications of our results for a number of scalar field models of cosmic birefringence. In particular, we demonstrate that models predicting an oscillatory dependence of birefringence on redshift can be constrained independently of the absolute polarization angle calibration. We discuss prospects for improving these constraints with future radio surveys and redshift measurements.
\end{abstract}


\section{Introduction}


There is a long tradition of using standard candles and standard rulers in astronomy without necessarily understanding the detailed astrophysics of the objects being used, for example, Cepheid variables and type 1a supernovae. In this work we use extragalactic radio sources as ``standard crosses'' \citep{2026PhRvL.136d1004N}; in the emission from many radio sources there is a well-defined structural position angle (PA) and  also a polarization $E$-vector position angle (PPA) which have an empirical tendency to be perpendicular to each other. Although the astrophysics behind this tendency is complicated, given such a correlation we can use this ``standard cross'' property to look for evidence of cosmic birefringence. In fact,  using  source polarizations to constrain cosmic birefringence has a long history \citep{1997PhRvL..78.3043N, 1997PhRvL..79.1801W,  1997astro.ph..4285L, 2010ApJ...715...33D}.  Now with the increasing number of source polarization measurements available, especially for radio sources, the constraints that can be obtained become more interesting. 

Electromagnetic (EM) waves reach us from objects at great distances in the Universe, up to and including distances corresponding to the redshift of the Cosmic Microwave Background (CMB). The plane of polarization of these waves may be rotated on passage through intervening matter and magnetic fields, particularly at long wavelengths where Faraday rotation of the plane of polarization is important. However, the position angle of the plane of polarization of the electric vector of the EM radiation ($\alpha\equiv\frac{1}{2}\tan^{-1}(U/Q)$, where $Q$ and $U$ are the Stokes parameters representing linear polarization) should not change on passage through vacuum. If it could be established that such a change were occurring, after having compensated for any Faraday rotation, this would imply a violation of Maxwell's equations and hence a fundamental breakdown of classical physics. Modifications to Maxwell's laws have been suggested which would predict this rotation, cosmic birefringence (CB), with the most widely studied mechanism involving interactions with fields associated with exotic particles such as axions \citep{Carroll1990}.

Until recently only upper bounds on CB had been obtained from CMB measurements~\citep{PhysRevLett.102.161302,wmaplimit,refId0}. Using a new technique~\citep{Minami:2019ruj} that removes the global rotation due to instrumental effects using foregrounds, a detection of CB has been claimed by \citet{Minami:2020odp} using data from the {\it Planck} satellite~\citep{LAMARRE20031017}. In particular, they found a global rotation $\beta_{\rm CMB}=(0.35\pm 0.14)^{\circ}$ at $68\%$ confidence level. Subsequently, various works have confirmed that there is definitely a correlation between the $E$ and $B$ modes of the observed over a wide range of frequencies~\citep{Eskilt:2022cff,Eskilt:2023nxm,2022NatRP...4..452K,Diego-Palazuelos:2022dsq,Diego-Palazuelos:2022cnh}. Even more recently, \citet{Diego-Palazuelos:2025dmh} published constraints using the Atacama Cosmology Telescope (ACT) which uses a model for the instrument to  obtain $\beta_{\rm CMB}=(0.215\pm 0.074)\,^{\circ}$ and a combination of ACT and {\it Planck} has obtained $\beta_{\rm CMB}=(0.277\pm 0.057)^{\circ}$ corresponding to significance $4.8\sigma$ and a $3.5\sigma$ rejection of $\beta=0$~\citep{Eskilt:2026imm}.




In principle, rotations in $\alpha$ can be detected in EM waves from discrete astrophysical objects if we have prior knowledge of the polarization position angle of the radiation at the point where it was emitted, $\alpha_{\rm em}$. Active Galactic Nuclei (AGN) in which a central energy source ejects matter and radiation along a well-defined axis are good candidates. 
A detailed knowledge of the astrophysics of the radio sources we use is not required (for a detailed discussion of the physics of radio sources see \citealt{1984ARA&A..22..319B}) but it is helpful to build a simplified picture of radio sources in order to understand the effects we see when we include a wide variety of source types. We focus on accretion-powered objects; star-forming galaxies may also be able to be used as standard crosses~\citep{Brown:2010rr,Harrison:2020zsv,2025PhRvL.134p1001Y,Dai:2026zaj} but we will not discuss them here. The sources we are mainly interested in are those powered by accretion on to a black hole resulting in the production of twin, oppositely directed, relativistic jets of plasma which interact with their environments in different ways. The jets themselves produce synchrotron radio emission which generally appears one-sided because of relativistic beaming. The jet emission is polarized with a position angle determined by the magnetic field which tends to follow the flow of plasma along the jet. If sources are used which are dominated by emission from jets, it is a reasonable assumption that the structural and polarization $E$-vector position angles should intrinsically be perpendicular, i.e. the magnetic field parallel to the jet.  However, increasing the number of useable objects by relaxing the selection criteria to include all radio source types, makes the situation more complex. Jets interact with their environments to produce a variety of additional radio structures. They generally slow down during their propagation and, depending mainly on radio luminosity, a jet can quickly slow to subsonic speeds leading to plumes of emission producing what are known as Fanaroff and Riley type 1 (FR1, \citealt{1974MNRAS.167P..31F}) structures or, alternatively, maintain its speed before ploughing into the intergalactic medium producing a termination shock perpendicular to the jet propagation direction. This leads to the production of strong radio lobe emission, and a radio source classified as FR type 2; such sources are often referred to as ``edge brightened'' as the majority of the radio emission originates at the far edges of the source. What is relevant to the current discussion is that the magnetic fields in the FR2 lobes tend to be parallel to the shocks and therefore the polarization position angle parallel to the line joining the lobes. In FR2 objects, particularly at lower frequencies, the lobe emission dominates over the jet emission. In FR1s the direction of the polarization depends on the relative strengths of the jet and plume emission. Jet polarized emission is as usual perpendicular to the flow direction while that from the plumes can be quite chaotic. In the radio population as a whole one might expect two peaks in the difference between structural and polarization position angles, one at around zero degrees and one at 90 degrees. Both are useful in the context of the current discussion. We emphasize that what we have outlined above  are expected statistical trends and the significant number of sources with complex structures just add noise.  
We define for the rotation of the plane of polarization in a radio source $\beta_R\equiv((\theta-\alpha)\mod{180^{\circ}})-90^{\circ}$  where $\theta$ is a structural position angle, expecting in the absence of cosmic birefringence the distribution of $\beta_R$ for a sample of sources to have peaks at zero and $\pm90^{\circ}$. Here, and throughout the paper, we use the CMB convention for $\beta$, in which a positive value corresponds to a clockwise rotation of the $E$-vector on the sky. This is opposite to the IAU convention, in which the rotation of the Stokes $Q$ and $U$ is given by $(Q+iU)^{\prime}=e^{2i\beta}(Q+iU)$ for a rotation of magnitude $|\beta|$, giving an anticlockwise rotation for a positive $\beta$.

Both random and systematic errors interfere with determinations of birefringence. Random errors arise due to complex physical interactions within the source which introduce noise into $\theta$, $\alpha$ or both. 
These random errors can in principle be beaten down by  using larger samples. Systematic errors are more concerning, and mostly relate to the difficulty in absolute position angle calibration of radio interferometers. These are likely to be the major obstacle to constraints of birefringence at the $\sim$0.1$^{\circ}$ level needed for competitiveness with the CMB birefringence results.

In a previous work (\citealt{2026PhRvL.137f1001B}, hereafter BJB) we used the Radio Fundamental Catalogue (RFC, \citealt{2025ApJS..276...38P}), a  collection of observations of 21942 radio sources using Very Long Baseline Interferometry, to obtain $\theta$ for bright radio sources using parts of the radio jets within $\sim$50\,pc of the radio core. This was combined with the Cosmic Lens All-Sky Survey (CLASS, \citealt{2003MNRAS.341....1M,Jackson:2007vm,Joshi:2007yf}) catalogue of strong flat-spectrum radio sources, which were observed with polarization  using the VLA at $\sim$200\,mas resolution, or about 1-2$\,$kpc scales, to obtain $\alpha$. This yielded a null result for the mean value of $\beta_R$, $\mu_\beta$, at the level of about 0.6$^{\circ}$. 

Here, we discuss the progress that can be made using surveys other than the Radio Fundamental Catalogue and CLASS survey, mainly using Data Release 2 of the SPICE-RACS survey \citep{2026PASA...43...89T} made using ASKAP. We note that \cite{bruggen2026} have also used ASKAP observations at similar frequencies as we have but from the ASKAP survey POSSUM to constrain birefringence. In section 2 we discuss the available data, together with the limitations of each survey and their vulnerability to random and systematic errors. In section 3 we present some results for the quantity $\mu_\beta$, first for SPICE-RACS and subsets of the available data, and then for older surveys. In section 4 we interpret the results in terms of models for the variation $\beta(z)$ between CMB redshifts and the range $z=0-4$ in which radio sources provide constraints. Finally in section 5 we draw together the conclusions and make suggestions for future work. 

\section{Available data}


\begin{table*}
    \begin{tabular}{lccccccp{50mm}}
    Survey & Ref. & Frequency & Resolution & Number of objects & 3$\sigma$ sensitivity & Polarization & \\
     & &/GHz & /$^{\prime\prime}$ & /10$^3$ & /(mJy/beam)&available&\\
    RFC   &[1] &2-24&$\sim$0.001&22&0.1-1&no&\\
    CLASS   &[2]&8.4&0.2&16&1.2&yes&\\
FIRST &[3] & 1.4&5&950&0.6&no&\\
SPICE & [4]&0.8-1.1&15&$\sim$4000&0.6&yes&\\    
    NVSS &[5] & 1.4&45&1900&1.3&yes&\\
    \end{tabular}
    \caption{Large radio surveys with structural information and/or polarization used here and in BJB, in order of resolution. References: [1]=\protect\cite{2025ApJS..276...38P};   [2]=\protect\cite{2003MNRAS.341....1M}; [3]=\protect\cite{1995ApJ...450..559B};[4]=\protect\cite{2026PASA...43...89T};[5]=\protect\cite{1998AJ....115.1693C}}
    \label{surveys}
\end{table*}

Many radio surveys have been carried out in the nearly 100 years since the birth of radio astronomy. Each survey differs in radio frequency, point-source sensitivity, resolution and sky coverage. We concentrate on some recent surveys, which are listed in Table~\ref{surveys}. In principle, radio surveys can measure both $\theta$, the on-sky angle for the ejection axis in an AGN, and $\alpha$, though the latter requires that the survey is appropriately calibrated in polarization.

The ideal survey would have as wide sky coverage as possible, for the maximum number of objects of any class, and high point-source sensitivity, which is especially important if polarization information is required, due to the generally low (1-10\%) level of polarized signal compared to total intensity. It should ideally also have resolution sufficient to distinguish the structures of individual AGN as well as to allow separation of different types of AGN from each other by their morphological characteristics. This is desirable because, as previously discussed, many different types of AGN exist that do not necessarily conform to the expected $\theta:\alpha$ relation.

In principle, the wavelength of the observation is less critical provided that Faraday rotation can be corrected for. The correction is proportional to the rotation measure, in rad\,m$^{-2}$ and the square of the wavelength in metres. For high Galactic latitude  sources with typical Faraday rotations of 10-20\,rad\,m$^{-2}$ this correction is $\sim1^{\circ}$ for the 8.4-GHz CLASS survey and more significant for NVSS and SPICE. Errors in this correction are predominantly random, as the Galactic Faraday rotation measure differs significantly over the sky. In practice, surveys significantly below 1\,GHz are problematic for polarization because depolarization effects, as well as rotation of the plane of polarization, become important. Very low frequency surveys, such as LoTSS at 151\,MHz \citep{lotssdr3}, are not likely to be useful for statistical studies of polarization position angles; we do not use it here while noting that it is a repository of structural position angles useful in future studies.




Our main results come from the SPICE-RACS survey at 799.5-1087.5\,MHz \citep{2020PASA...37...48M,2026PASA...43...89T}. This survey has been made using ASKAP observations, which differ in sky coverage from the POSSUM observations used by \cite{bruggen2026}. SPICE-RACS covers the sky south of $\delta\simeq50^{\circ}$N with a resolution of $\simeq15^{\prime\prime}$. We use this because it provides both $\alpha$ and $\theta$ -- and hence $\beta_R$ directly -- for by far the largest number of sources, because accurate Faraday correction is available from associated Faraday rotation measures, and because it is the most recent major survey of polarization. It contains over 3 million polarization detections at $>3\sigma$ and nearly 0.3 million at $>7\sigma$.

We also consider some older surveys, in order to test whether any non-uniformities seen in SPICE-RACS are visible and to further explore systematic effects which may affect the statistics of polarization in large radio surveys. These are the NRAO Very Large Array Sky Survey (NVSS, \citealt{1998AJ....115.1693C}), at 1.4\,GHz with resolution of 45$^{\prime\prime}$ covering the sky north of $-40^{\circ}$; and the Faint Images of the Radio Sky (FIRST, \citealt{1995ApJ...450..559B}) at 1.4\,GHz with a resolution of 5$^{\prime\prime}$ covering 10575 square degrees of sky, predominantly in the north. 
These are in addition to the two surveys already considered by BJB: the RFC survey of bright sources over the whole sky, at a range of GHz frequencies and resolutions of a few milliarcseconds, and the CLASS survey of northern flat-spectrum radio sources at 8.4\,GHz and 200\,mas resolution.

All of these surveys give information on the position angle of the source ejection axis, with the exception of CLASS whose combination of resolution and selection of flat-spectrum radio sources usually yields only point sources in the radio images. For any survey the characteristic scale of the measurement of a position angle is close to the angular resolution, and corresponds to a typical physical scale of about 500\,kpc for NVSS down to a few tens of parsecs in the case of RFC. If there are no jet bends, and all radio sources contain structure produced by the same physical mechanism, the choice of survey would not matter. However, jets do bend and therefore it becomes important to choose a survey resolution to match as close as possible the scale on which polarized emission is produced. 

All the polarization results require accurate calibration which in the end relies on observations of calibration sources both to reference observations to an absolute angle on the sky and to correct for instrumental imperfections. Corrections for instrumental polarization can be achieved either by observations of a zero-polarization source (3C84 in the case of CLASS, or PKS1934$-$638 for ASKAP observations) or by observations of a calibrator source of unknown polarization at different parallactic angles (as in the case of NVSS) in which both the instrumental polarization and the degree of calibrator polarization can be solved for. Errors in this process are likely to be small, and largely but not completely random rather than systematic. Polarization observations must also be calibrated in order to correct the measured angle of the plane of polarization to a true angle on the sky. This is done for ASKAP by injection of known polarized signals on the dishes, together with a third roll axis to keep the feeds aligned in a constant direction, and in other arrays by observations of a standard calibrator source, typically 3C286 for observations in the northern hemisphere. This aspect of the calibration process is  crucial as any error appears as a systematic offset in $\alpha$, and hence $\beta_R$, and therefore sets a limit on the accuracy of any use of radio sources to determine $\mu_\beta$. The original CLASS survey, for example, used the standard value of $33^{\circ}$ for the polarization position angle of 3C286, which was revised slightly upwards following the work of \cite{2013ApJS..206...16P} which found a frequency dependence of this angle. Systematic error in this source is likely less than 1$^{\circ}$, although both time-variability and frequency dependence in the other CLASS calibrator, 3C48, produces a correction a factor of several greater than this. The ultimate astronomical source of polarization angle calibration, and hence of systematic error, is observations of the planet Mars, whose  polarized radiation vectors should show a centrosymmetric pattern and which gives errors of about $1^{\circ}$ at 5\,GHz \citep{2013ApJS..206...16P}. For SPICE-RACS, comparison of the on-array calibration with standard calibrators such as 3C286 yields an estimate of $5^{\circ}$ for the absolute calibration accuracy. We return to discuss this systematic in section 5. 

\section{Results}

\subsection{SPICE-RACS}






We begin with the SPICE-RACS catalogue of \cite{2026PASA...43...89T}, de-duplicating entries within 3$^{\prime\prime}$ as necessary in the case of overlapping tiles by keeping the one closest to the tile centre. Often, multiple components (corresponding to multiple entries  in the SPICE catalogue) are associated with a single astrophysical source, where each component has its own PPA and associated error. We group components into sources using a friends-of-friends algorithm with a connection length of 45$^{\prime\prime}$ (alternatively the internal SPICE source-id parameter can be used and gives very similar results, within 0.5$\sigma$).
For sources consisting of a single SPICE component, its PA is just the deconvolved major axis in the case that the source is resolved. For multiple-component sources, we derive the PA from the flux-weighted principal axis of the group of components, and can then derive a value of $\beta_R$ for each SPICE source with a significant polarization detection. The process of identifying a PA from groups of components works significantly better than just using each component's individual PA or taking components within a certain radius of an NVSS source. 

One can take two approaches to dealing with the diversity of source structures which are present in the SPICE-RACS catalogue: one can use available morphological information, together with a machine classification, to pick a well-behaved subset of sources as in the case of \citet{bruggen2026} who selected double sources, or simply accept that all source components contain some useful information which is the approach we adopt.

\begin{figure}
    \includegraphics[width=9cm]{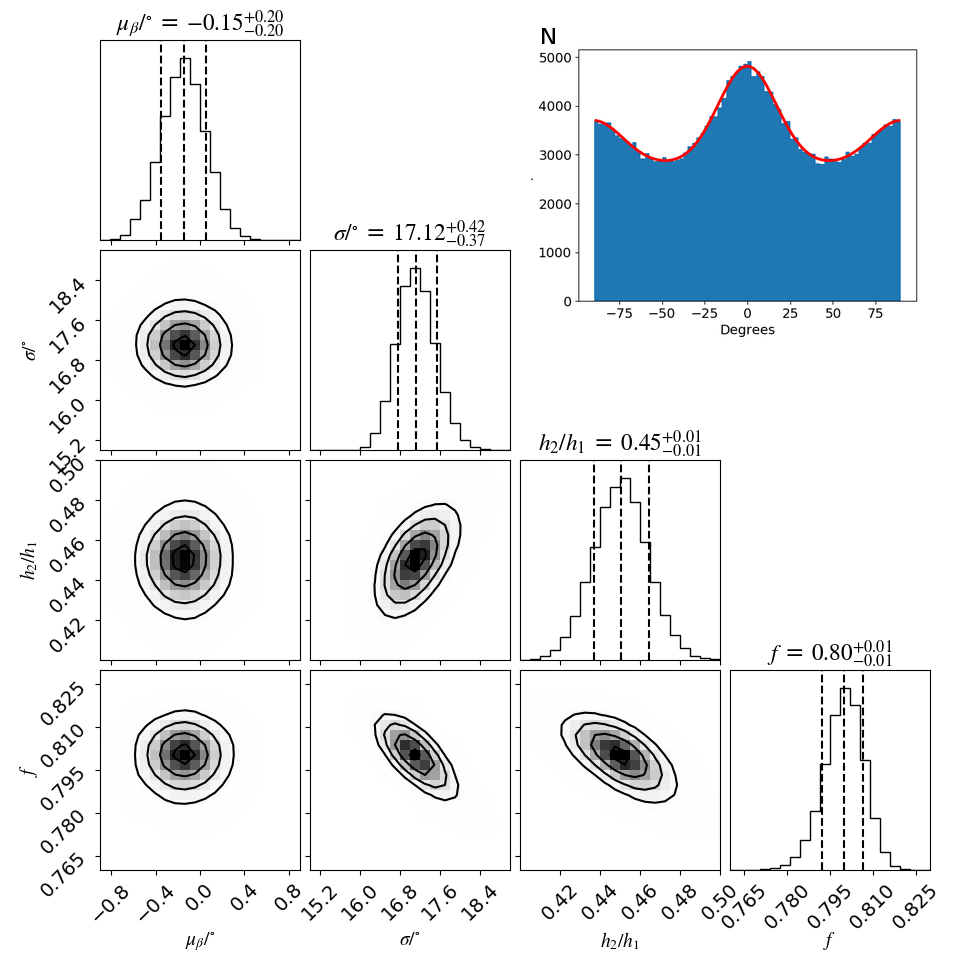}
    \caption{Differences of $\beta_R$ for SPICE (structural minus polarization  position angles, plus $90^{\circ}$); the histogram of $\beta_R$ is fitted with a uniform background plus two Gaussians of equal width and separated by $90^{\circ}$, with free parameters as in Fig.~\ref{nvss_pa_ppa}. Only detections at $>7\sigma$ in polarized flux density are used, with equal weights. The estimate of $\mu_\beta$ is ($-$0.15$\pm$0.20)$^{\circ}$ both from an unweighted bootstrap fit  and the MCMC estimator. The best fit is overlaid in red on the histogram. Further reduction in the error is possible by weighting of the bootstrap fit (see text).}
    \label{spice_ppa_pa}
\end{figure}

The resulting histogram for $\beta_R$, together with the MCMC fit and error estimation for the four parameters (width of the two Gaussians at 0$^{\circ}$ and 90$^{\circ}$, $\sigma$, constrained to be equal; centroid of the first Gaussian, $\mu_\beta$; ratio of the heights of the two Gaussians, $h_2/h_1$; fraction in flat background $f$) is shown in Fig.~\ref{spice_ppa_pa} for sources with polarization that is detected at $>7\sigma$ significance. The shape of the histogram is very similar to that obtained by \cite{bruggen2026}. This histogram is fitted, and errors determined using the {\sc emcee} package \citep{Foreman_Mackey_2013}. We assume a log-likelihood based on independent Gaussian errors, and flat priors for widths $3^{\circ}<\sigma<90^{\circ}$, centroids $-20^{\circ}<\mu_\beta<20^{\circ}$, $0<h_2/h_1<2$ and $0<f<1$.
Errors obtained by bootstrapping over components give very similar results. In this way we obtain a fitted maximum value of $\mu_\beta=\left(-0.15\pm0.20\right)^{\circ}$, which on its own has an error better than the RFC-CLASS comparison undertaken by BJB and is only a factor $\sim$3 worse than the CMB values and a factor $\sim$2 smaller than that obtained by \cite{bruggen2026}. The cutoff at 7$\sigma$ appears to be an optimal balance between adding noise from lower signal-to-noise sources and lowering the number of sources if the cutoff is raised. In particular, polarized fluxes follow the Rice distribution, which differs significantly from a normal distribution at SNR$\lesssim$3, and detections at this level are likely to have little impact.

\begin{figure*}
\begin{tabular}{cc}
    \includegraphics[width=9cm]{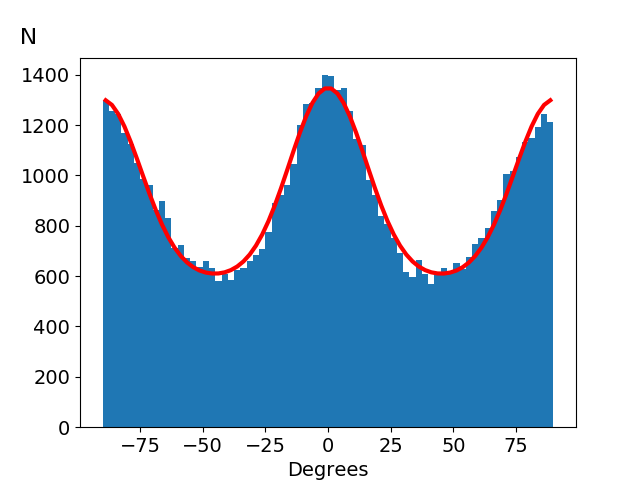}&\includegraphics[width=9cm]{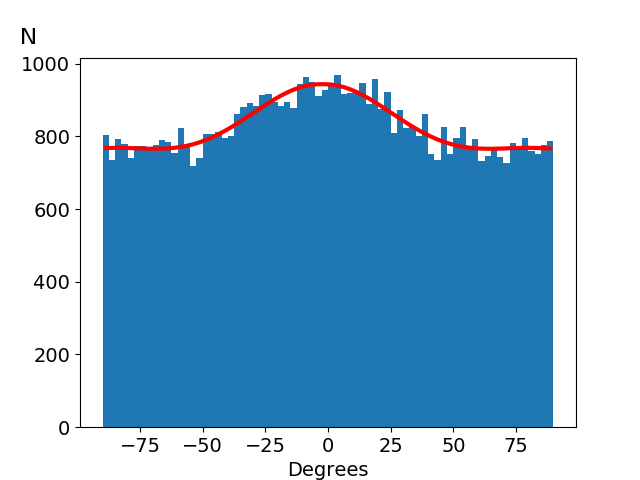}\\
    \end{tabular}
    \caption{As Fig.~\ref{spice_ppa_pa} but for the upper ($F_p>0.104$) and lower ($F_p<0.0343$) quartile of fractional polarization $F_p$. Note the much lower background and higher peak at $\pm$90 in the upper quartile.}
    \label{spice_ppa_pa_q}
\end{figure*}

\begin{figure*}
\begin{tabular}{ccc}
    \includegraphics[width=6cm]{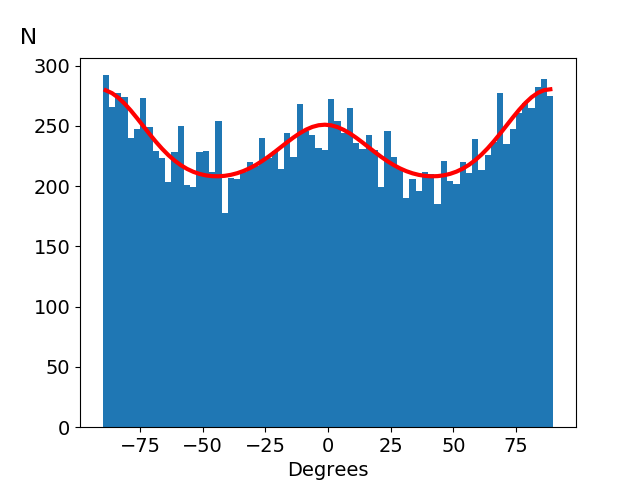}&\includegraphics[width=6cm]{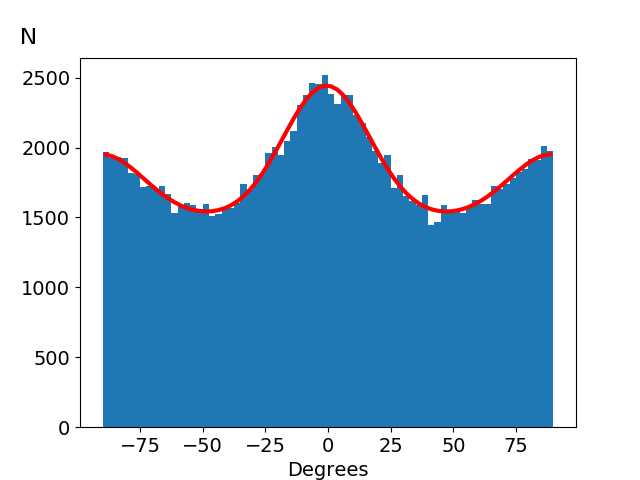}&\includegraphics[width=6cm]{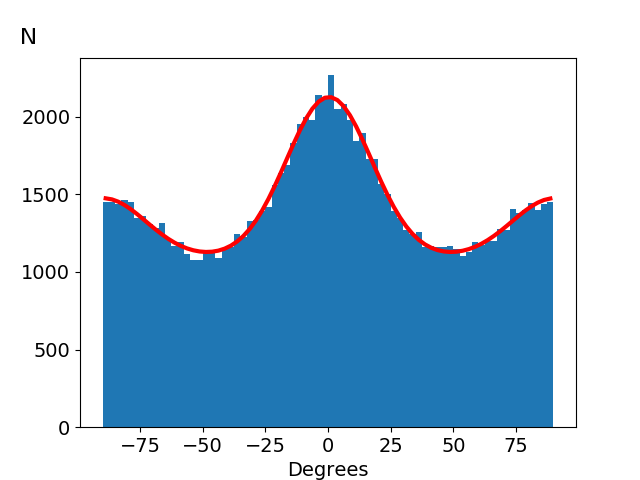}\\
    \end{tabular}
    \caption{As Fig.~\ref{spice_ppa_pa} but for solitary sources (of major axis $>5^{\prime\prime}$, using their own deconvolved PA) which are not part of a larger association (left), sources which are part of a larger association and towards the centre (middle), sources which are part of a larger association and towards the edge (right). Note the relative prominence of the $\pm$90 component.}
    \label{spice_ppa_pa_r}
\end{figure*}

We have explored more refined ways of weighting the data, other than a simple SNR cut, in order to maximise the useful signal. To this end, we note that (see Fig.~\ref{spice_ppa_pa_q}) the contrast between signal and background is much higher for sources with higher fractional polarization, and these sources also have a much larger secondary peak at $\beta_R\simeq 90^{\circ}$. The optimum weight that is found after a number of trials, is achieved with weights proportional to the product of the signal-to-noise of the polarized flux detection and the fractional polarization, with upper and lower cutoffs at 0 and 10. In this way a bootstrap analysis gives $\mu_\beta=(0.09\pm0.16)^{\circ}$ as the final constraint. 
Most of the signal in this correlation comes from sources consisting of groups of components rather than individual resolved sources (Fig.~\ref{spice_ppa_pa_r}), but it appears that solitary sources have a larger $\beta_R\simeq 90^{\circ}$ secondary peak. If we separate sources which are less than half the distance from the centre to the edge of the parent object, or more than half, we find little difference in the predominance of the secondary peak.

\begin{table*}
    \begin{tabular}{p{84mm}ccccc} \hline
    Quantity & N & $\mu_\beta/^{\circ}$ & $\sigma/^{\circ}$ & $h_2/h_1$ & $f$ \\ \hline
        \multicolumn{5}{l}{\bf SPICE PA - SPICE PPA:} \\
    All components of polarized SNR$>$7, $b_{\rm maj}>5^{\prime\prime}$ only, own PA: &159894 &0.41$\pm$0.28&23$\pm$1&0.21$\pm$0.04&0.75$\pm$0.02 \\
    Unassociated components, pol. SNR$>$7, $b_{\rm maj}>5^{\prime\prime}$ only, own PA: & 16836 & $-$1.3$\pm$1.2 & 21$\pm$7 & 1.4$\pm$0.3& 0.8$\pm$0.2  \\
    Associated components in outer part of source, pol. SNR$>$7, group PA: & 102842 & 0.4$\pm$0.3 & 17.1$\pm$0.5  & 0.37$\pm$0.02& 0.76$\pm$0.01 \\
    As previous row, in inner part of source & 132128& $-$0.6$\pm$0.3&17.4$\pm$0.7&0.48$\pm$0.02&0.81$\pm$0.01 \\
    {\bf PA from FoF group for multiples, own PA (if deconvolved major axis$>5^{\prime\prime}$) for resolved singles:}&&&&\\
    Using SNR cut at 5 in polarized flux & 405010 & $-$0.17$\pm$0.24&17.3$\pm$0.5&0.49$\pm$0.02&0.86$\pm$0.01\\
    Using SNR cut at 7 in polarized flux$^{\dagger}$& 251806 & $-0.15\pm$0.20 & 17.1$\pm$0.4  & 0.45$\pm$0.01 & 0.80$\pm$0.01\\
    As $\dagger$, but for upper quartile of fractional polarization $F_p>0.104$ &65075&$-$0.0$\pm$0.2&15.4$\pm$0.4 & 0.94$\pm$0.02&0.65$\pm$0.01 \\
    As $\dagger$, but for lower quartile of fractional polarization $F_p<0.0343$ &59557&$-$2.2$\pm$1.3&33$\pm$3&0.4$\pm$0.2&0.75$\pm$0.17 \\
    As $\dagger$, but weighted by min(SNR (polarized) $\times$ pol. fraction, 10) & 251806 & 0.09$\pm$0.16&&&\\
\multicolumn{5}{l}{\bf NVSS PA - NVSS PPA:} \\
    All sources resolved with NVSS, with NVSS polarization SNR$>$3&57664&$-$2.9$\pm$0.5&22$\pm$2&0.3$\pm$0.1&0.7$\pm$0.1 \\
    As above, declination$<0^{\circ}$&21706&$-$6.4$\pm$0.8&21$\pm$4&0.3$\pm$0.1 &0.8$\pm$0.1\\
    \multicolumn{5}{l}{\bf FIRST PA - NVSS PPA:} \\
    All NVSS sources with polarized SNR$>$3, resolved with FIRST or multiple FIRST IDs &39862&$-$2.5$\pm$0.5&19$\pm$3&0.60$\pm$0.05&0.7$\pm$0.1 \\
    \end{tabular}
    \caption{Measured values from histograms of $\beta_R$ in various samples of PA ($\theta$) and PPA ($\alpha$).}
\end{table*}

Examination of the distribution of the structural PA, $\theta$, as a function of angle shows that it is strongly non-uniform, with peaks close to $0^{\circ}$, subsidiary peaks, and an overall slope. These effects decrease somewhat but do not vanish at high southern declinations, consistent with the interpretation that the elongated beam for observations at high zenith angles is responsible for the non-uniformity. As we have previously argued, however, the distribution of $\beta_R$ should be usable for the detection of birefringence {\it provided} that the distribution of $\alpha$ is either uniform with angle, or that any features in it are uncorrelated with the structural position angle. In fact the distribution of $\alpha$ is indistinguishable from uniform.

\begin{figure}
\begin{tabular}{cc}
    \raisebox{.05\height}{\includegraphics[width=3.1cm]{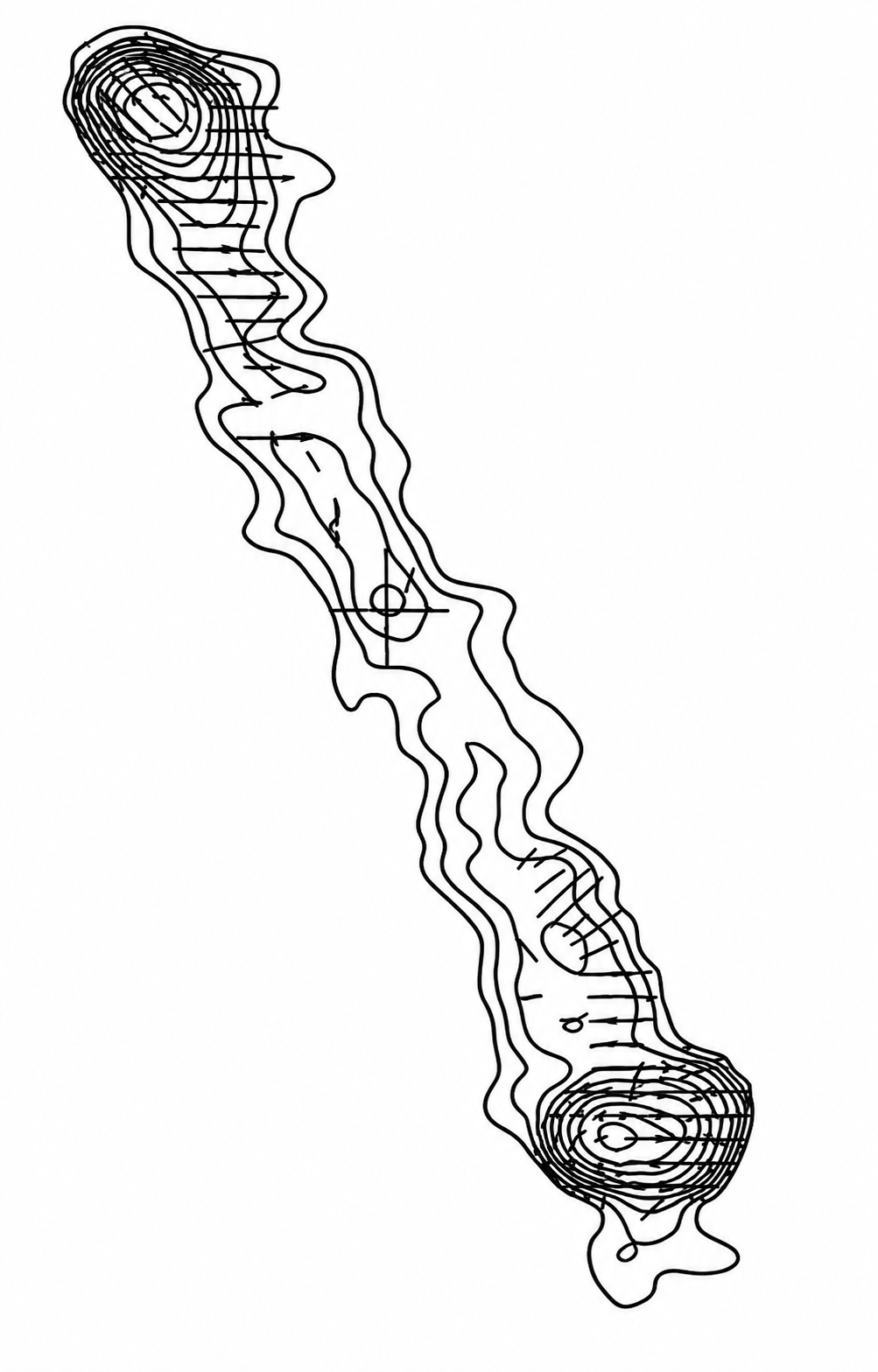}}&\includegraphics[width=4.5cm]{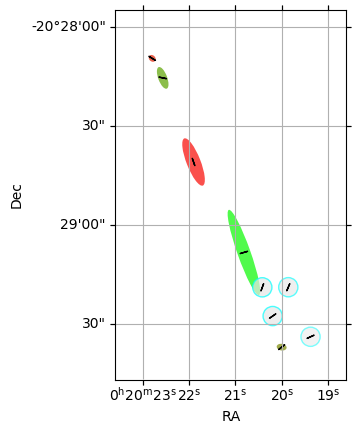}\\
    \end{tabular}
    \caption{Example source (B0017$-$207 reproduced from \citealt{IshwaraChandra1998}) showing how a typical classical double source maps on to a series of SPICE components. The right hand panel identifies SPICE components with their ellipticities indicated by the ellipses, whose colours represent alignment of the polarization E-vector with the structural PA of the source (green=perpendicular through to red=parallel). Cyan circles are unresolved  or unpolarized (SNR$<$3) components. }
    \label{example_src}
\end{figure}

The existence of the two clear peaks in the $\beta_R$ histograms is surprising given the complex astrophysics and resulting diverse morphology of radio sources. That there are peaks at $0^{\circ}$ and $90^{\circ}$  is perhaps to be expected and must clearly be related to regions in which the magnetic  field either follows the flow of the radiating plasma or is compressed in shocks perpendicular to the flow (Fig.~\ref{example_src}). One thing that our study highlights is that from the smallest scales of $\sim$parsecs to that of up to $>$100\,kpc the magnetic field direction within the radiating plasma is related to that imposed during the initial formation of the jet. 


\cite{2025PhRvL.134p1001Y} have proposed using star-forming galaxies specifically  to study birefringence.  The proportion of radio sources which are star-forming galaxies increases as the flux density limit of the survey from which they are selected  decreases. However, the number of sources in our SPICE-RACS sample which are star-forming galaxies is likely to be small for two reasons: the average fractional polarization for star-forming galaxies is lower than that for AGN-powered ones \citep{2020MNRAS.499..334S} and the radio sizes of the star-forming galaxies are typically $\leq$1 arcsec, hence most will be unresolved and, therefore, have no measurable structural position angle in SPICE-RACS which has a typical angular resolution $\sim$15 arcsec.  Further investigation of the detailed astrophysics involved in the assortment of objects in our sample is beyond the scope of this paper, but we note that with radio sources, whatever the underlying astrophysics, nature has gifted us with a tool with which to study cosmological effects.


\subsection{Analysis of legacy surveys}

Polarization information is available from a number of older surveys: NVSS, containing nearly 1.9 million sources of which $\sim$110000 have detections of polarized flux at $>3\sigma$ and 40000 at $>7\sigma$ and CLASS, which contains 4920 detections at $>3\sigma$ and 2659 at $>7\sigma$. Compared to BJB who only used the CLASS polarization measurements, which by design sample polarization from emission at $<200\,$mas ($\sim$1-2\,kpc) scales, NVSS has an order of magnitude more measurements available but of much more diverse source populations. For individual NVSS sources we do not have rotation measures, therefore we correct polarization angles using the \cite{2022A&A...657A..43H} Galactic Faraday rotation maps.



\begin{figure}
    \includegraphics[width=8.9cm]{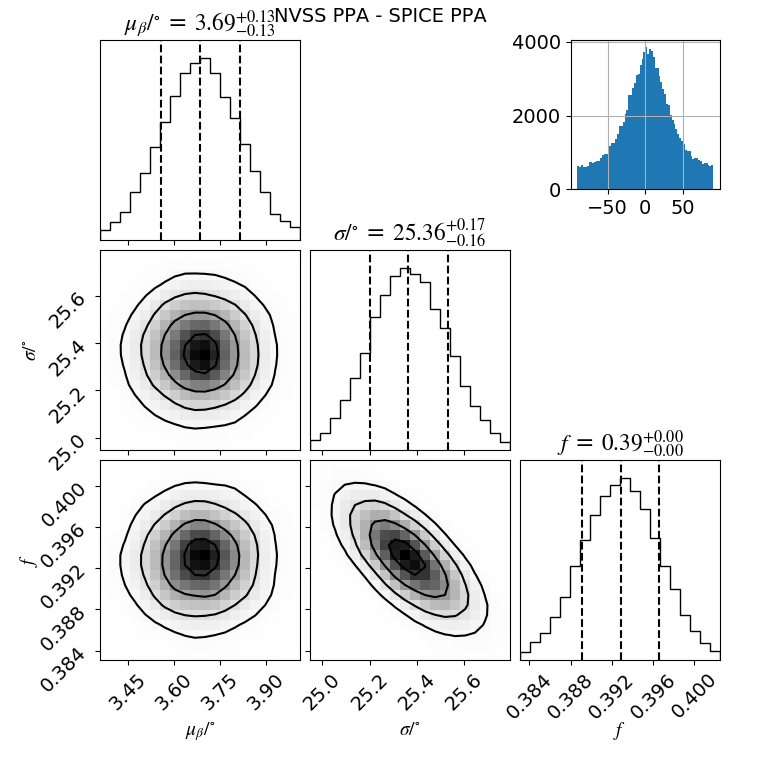}
\caption{Differences of NVSS and SPICE polarization position angles for sources with SPICE signal-to-noise of $>7$ in the polarized signal. Left panel: The histogram is shown in the top right, showing a clear peak around 0$^{\circ}$. An MCMC fit using a baseline (representing a uniform background population in the difference angle) and single Gaussian has been made to this distribution, the results of which are shown in the bottom left. A variable fraction $f$ of sources are assigned to the background, and the remainder are contained in the Gaussian of variable width (SIGMA) and centre. The histogram is clearly peaked at a non-zero value which is fitted to be $3.69^{\circ}\pm0.13^{\circ}$. }
    \label{nvss_spice}
\end{figure}

The absence of systematic biases in polarization position angle measurements is a prerequisite for our investigations.  Because there is considerable overlap between the NVSS, CLASS and SPICE survey footprints, and hence objects, we can look for possible biases by comparing polarization position angles obtained by the different surveys directly. The comparison of NVSS and SPICE is interesting, and the result is shown in Fig.~\ref{nvss_spice}. The distribution of difference in polarization position angle is well fit by a combination of a flat baseline, representing a population in which the polarization angles from the two surveys are randomly aligned, together with a Gaussian distribution. The three parameters which are allowed to vary are the fraction of sources, $f$, in the unaligned population, together with the width and centre of the aligned population; the height of the Gaussian is set by the requirement that the Gaussian contain a fraction 1-$f$ of sources. 

\begin{figure}
    \includegraphics[width=8cm]{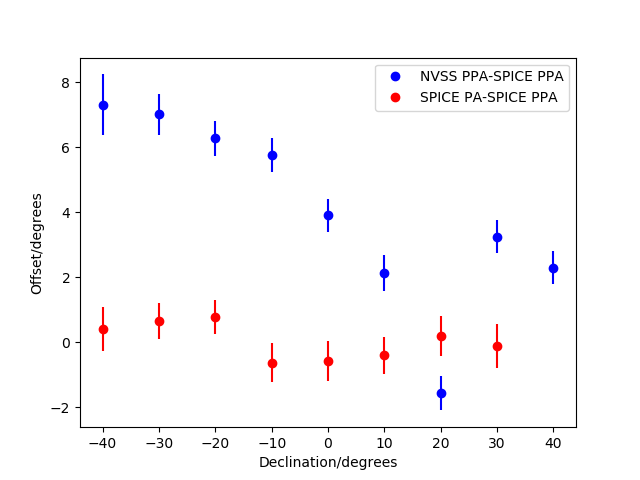}
    \caption{Variation of the difference between NVSS and SPICE polarization position angles of the same sources (blue) and the difference between SPICE flux-weighted polarization position angle from SPICE components within the NVSS source, with SPICE position angle (red). The variation is attributable to a variation in NVSS polarization position angle with declination.}
    \label{decvar}
\end{figure}

\begin{figure}
    \includegraphics[width=8.9cm]{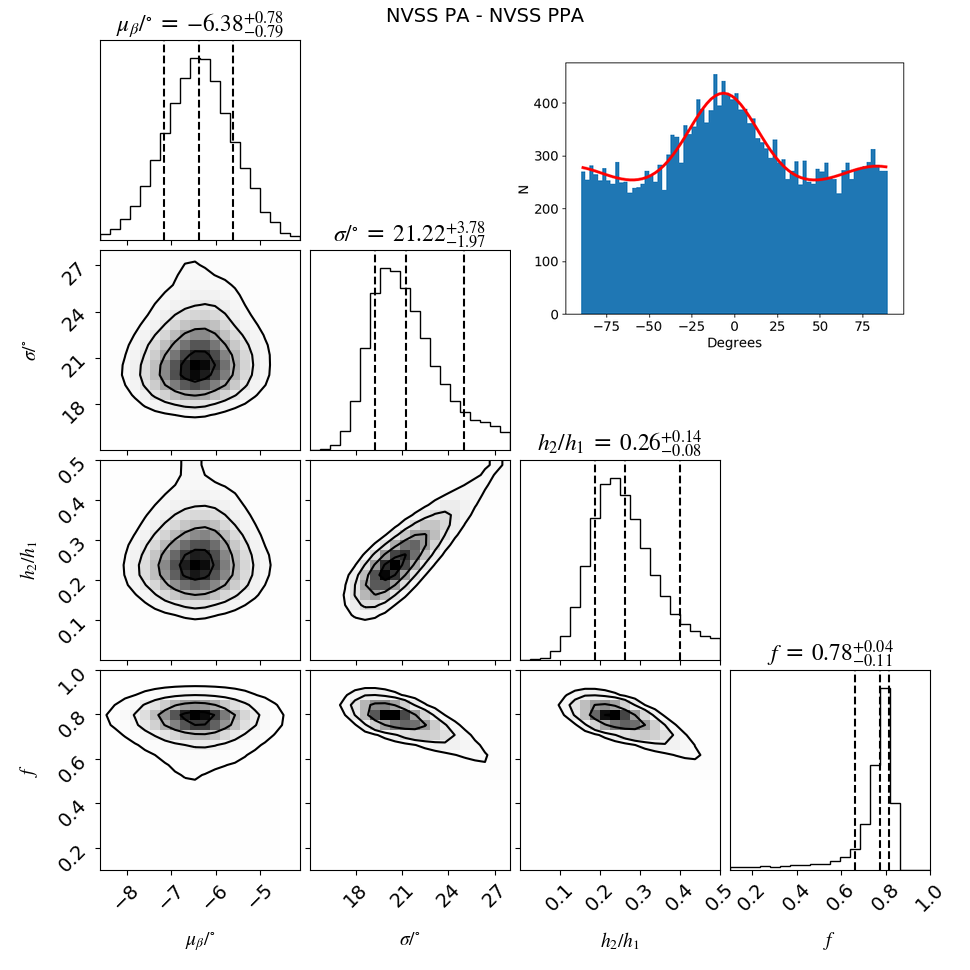}
    \caption{Differences of NVSS structural position angle and polarization position angle, plus 90$^{\circ}$, for sources below declination $0^{\circ}$ and polarized SNR$>$3; the histogram is fitted with a background plus two Gaussians of equal width and 90$^{\circ}$ apart, with the ratio of peak heights $h_2/h_1$ being a free parameter.  Fits are degenerate in most variables except the centroid, which appears well constrained.}
    \label{nvss_pa_ppa}
\end{figure}

The interesting aspect is that the histogram of difference angles has a peak significantly different from zero, at 3.69$^{\circ}\pm$0.13$^{\circ}$. Further investigation reveals a strong declination dependence (Fig.~\ref{decvar}) of the difference. This is approximately fitted with zero difference at $\delta=40^{\circ}$N, increasing by 1$^{\circ}$ for every 10$^{\circ}$ decrease in declination, down to the NVSS survey limit of $\delta=-40^{\circ}$. This strongly suggests an instrumental origin within the NVSS survey, as the difference between SPICE polarization position angles and structural position angles has relatively minor fluctuations over the declination range, consistent with strip-level calibration offsets of order 1$^{\circ}$-2$^{\circ}$ (which in turn suggests that any systematics in SPICE are at a lower level). 
This conclusion is reinforced if we plot the histogram of $\beta_R$ using NVSS structural and polarization position angles; we obtain a double-peaked histogram with peaks at approximately 0$^{\circ}$ and 90$^{\circ}$.  The inferred centroid is approximately $\mu_\beta=-6.4^{\circ}\pm0.8^{\circ}$ for sources with declination $\delta<0^{\circ}$ (Fig.~\ref{nvss_pa_ppa}) but whose difference from zero shrinks at higher declination. 

There is a previously observed tendency found in NVSS, unlike in the SPICE-RACS survey, for an over-representation of polarization position angles in the NVSS catalogue which are multiples of 45$^{\circ}$. This effect is due to CLEAN bias~\citep{Battye:2008ntm}. However, there is no obvious explanation for the variation in declination. It is likely that the origin is geometric, since observations of low-declination sources are likely to be undertaken at larger zenith angles. 

\begin{figure}    
    \includegraphics[width=9cm]{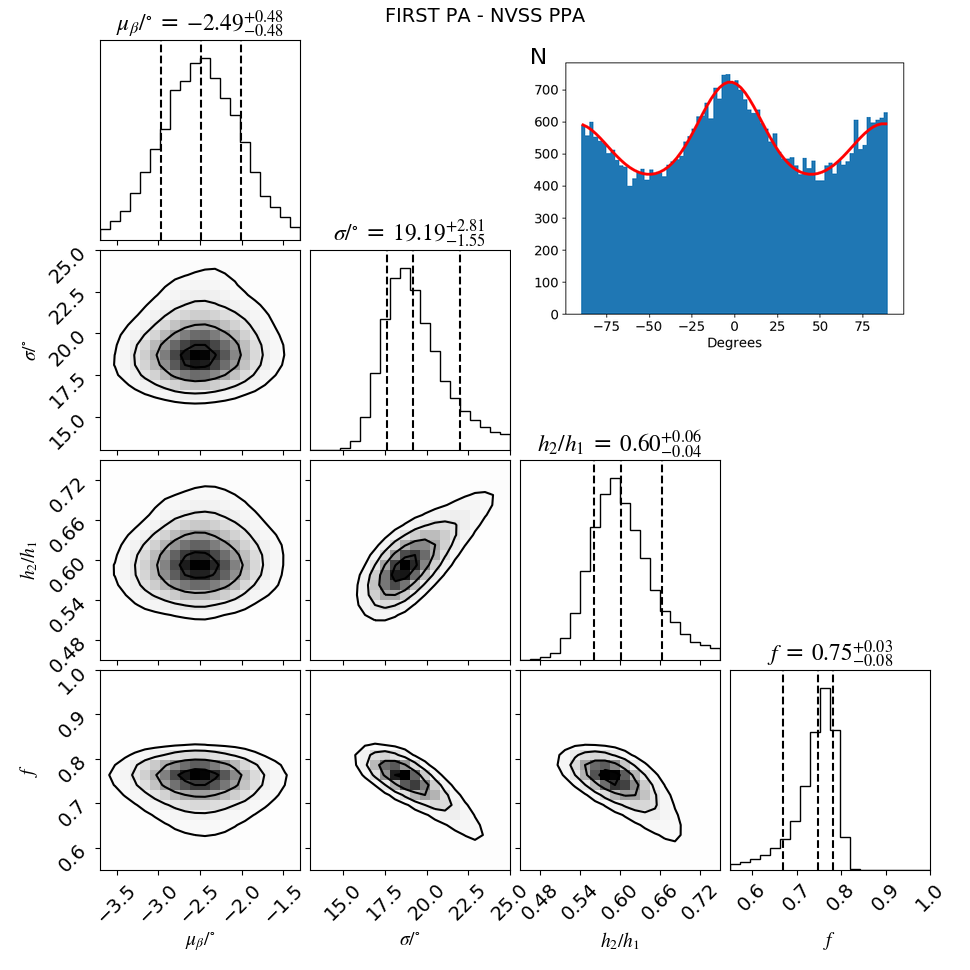}
    \caption{  Differences of FIRST structural position angle and NVSS polarization position angle; where multiple FIRST sources are close to an NVSS source the flux-weighted moment position angle is used, otherwise the deconvolved position angle for resolved single FIRST sources. The best fit is overlaid in red on the histogram. }
    \label{nvss_first}
\end{figure}

We finally remark that if we use the higher-resolution FIRST survey to provide structural position angles (the position angle of the one component in the case of resolved single sources and the flux-weighted moment in the case of multiple FIRST sources associated with a single NVSS source), we obtain a two-peaked histogram of $\beta_R$ (Fig.~\ref{nvss_first}) with approximately equal peaks around, but significantly offset from, 0$^{\circ}$ and 90$^{\circ}$. 


\

\section{Implications for models of cosmic birefringence}
\label{sec:physics}

The statistical precision of the measurements of $\mu_\beta$ are close to impinging on $\beta_{\rm CMB}$ but they are sensitive to a different redshift range. The best way to assess their coherence is with respect to models which predict $\beta(z)$. In this section we will do this for some simple models and make the strong assumption that there is no systematic error in either value. Therefore, this is intended to be indicative of the present situation rather than being a genuine attempt to rule out certain models. A similar study was performed by~\cite{Namikawa:2026ext} in the context of the data in BJB.

\subsection{Physical models}
\label{sec:models}

\begin{figure*}
\includegraphics[width=\textwidth]{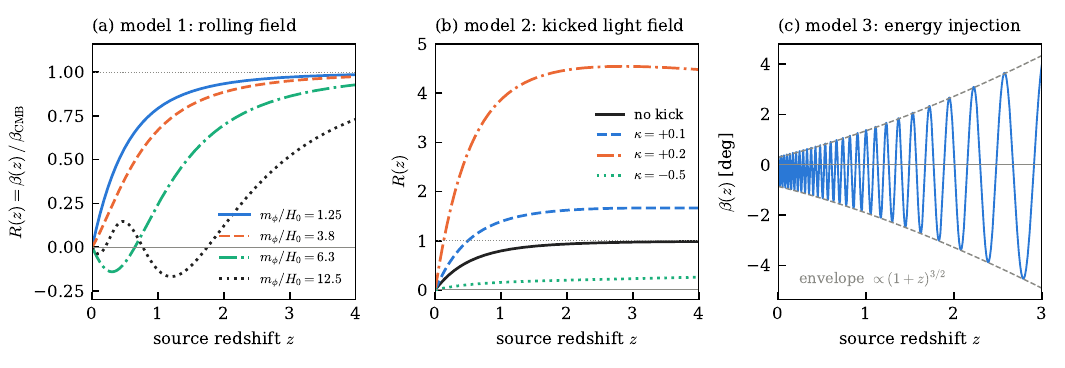}
\caption{The three models. (a) Model 1: ratio of the rotation of a source at redshift $z$ to that of the CMB, for different masses. (b) Model 2: the same for a light field, $m_\phi=1.25H_0$, given an impulsive kick of size $\kappa$ at $z_{\rm k}=20$; $\kappa>0$ is a kick away from the minimum of the potential. (c) Model 3: rotation at low redshift for $m_\phi=10^{-30.5}$\,eV and $\tilde\xi=11.3$, with $|g\phi_{\rm i}/2|=\beta_{\rm CMB}$; dashed lines show the $(1+z)^{3/2}$ envelope of equation~(\ref{eq:osc}).}
\label{fig:theory}
\end{figure*}

The most widely studied origin of cosmic birefringence is a pseudoscalar field $\phi$, such as an axion-like particle (ALP), coupled to electromagnetism through a Chern--Simons term, $\mathcal{L}\supset-\tfrac{1}{4}g\,\phi F_{\mu\nu}\tilde F^{\mu\nu}$~\citep{Carroll1990,Harari:1992ea,Carroll1998}. If the field is homogeneous, the plane of linear polarization of radiation emitted at redshift $z$ and observed today is rotated by
\begin{equation}
\beta(z)=\frac{g}{2}\left[\phi(t_0)-\phi(t(z))\right],
\label{eq:betaz}
\end{equation}
independent of frequency. The CMB measures $\beta_{\rm CMB}\equiv\beta(z_{\rm rec})$, whereas a sample of radio sources measures $\beta(z)$ averaged over its redshift distribution. These are different differences of the same field history, so it is convenient to work with the ratio
\begin{equation}
R(z)\equiv\frac{\beta(z)}{\beta_{\rm CMB}}=\frac{\phi(t_0)-\phi(t(z))}{\phi(t_0)-\phi(t_{\rm rec})}\,,
\label{eq:R}
\end{equation}
which does not depend on $g$ and depends only on \emph{when} the field moved. A model is then specified by $R(z)$, with its overall amplitude fixed by the measured $\beta_{\rm CMB}$. We consider three models of increasing complexity. Their parameters are summarized in Table~\ref{tab:models} and examples are shown in Fig.~\ref{fig:theory}.

\subsubsection{Model 1: a field that is frozen and then rolls}

For a field of mass $m_\phi$ in a quadratic potential, with no interactions other than gravity, the Klein--Gordon equation $\ddot\phi+3H\dot\phi+m_\phi^2\phi=0$ can be solved analytically in a flat matter--$\Lambda$ universe - we will assume that the field $\phi$ does not contribute significantly to the energy density of the Universe. With $y\equiv\tfrac{3}{2}\sqrt{\Omega_\Lambda}H_0t$ and $\hat m\equiv 2m_\phi/(3\sqrt{\Omega_\Lambda}H_0)$, a solution that starts from rest at $\phi_{\rm i}$ is $\phi=\phi_{\rm i}f(y)$ with
\begin{equation}
f(y)=\frac{\sin\left(\sqrt{\hat m^2-1}\,y\right)}{\sqrt{\hat m^2-1}\,\sinh y}\qquad(\hat m>1)\,,
\label{eq:f}
\end{equation}
and the corresponding expression with $\sin\rightarrow\sinh$ and $\hat m^2-1\rightarrow1-\hat m^2$ for $\hat m<1$. For $\hat m=1$ one can deduce that $f(y)=y/\sinh{y}$. The field is frozen by Hubble friction until $H\sim m_\phi$ and then oscillates with decaying amplitude. Since $f\rightarrow1$ at early times,
\begin{equation}
R(z)=\frac{f(y_0)-f(y(z))}{f(y_0)-1}\,,
\end{equation}
shown in Fig.~\ref{fig:theory}(a). The ratio is always less than 1, and $R\geq0$ for $m_\phi\lesssim5H_0$. For heavier fields, which have begun to oscillate, $R$ can be as low as $-0.3$. For a dark-energy-like field, $m_\phi\lesssim3H_0$, most of the evolution is recent and $R\simeq0.7$--$0.8$ at $z=1$: radio sources should see most of the CMB rotation, with the same sign. For $m_\phi\gtrsim10H_0$, which includes the masses relevant to early dark energy~\citep{Eskilt:2023nxm}, the field has largely decayed before $z\sim1$ and the signal from radio sources should be very low even if the CMB signal is real. 

\emph{Parameters.} The only parameter that affects $R$ is the mass. The field must have moved by today and must still be frozen at recombination, which requires roughly $H_0\lesssim m_\phi\lesssim H(z_{\rm rec})\simeq2\times10^4H_0$, or $10^{-33}\lesssim m_\phi\lesssim3\times10^{-29}$\,eV. The second parameter, the initial displacement, is fixed by the CMB angle: $|g\phi_{\rm i}|=2\beta_{\rm CMB}/|1-f(y_0)|$, which is $0.010$ for $m_\phi\gtrsim5H_0$, $0.047$ for $m_\phi=1.25H_0$, $0.28$ for $m_\phi=0.5H_0$, and grows as $m_\phi^{-2}$ for lighter fields.

\subsubsection{Model 2: a kicked field}

The field can be made to move differently by giving it a velocity or a kick - which are mathematically equivalent. A simple parameterization is an impulse at time $t_{\rm k}$ (redshift $z_{\rm k}$) applied to the frozen field, $\ddot\phi+3H\dot\phi+m_\phi^2\phi=P\,\delta(t-t_{\rm k})$, for which the solution at $y>y_{\rm k}$ is
\begin{equation}
\phi=\phi_{\rm i}f(y)+\hat P\,\frac{\sinh y_{\rm k}}{\sinh y}\,\frac{\sin\left[\sqrt{\hat m^2-1}\,(y-y_{\rm k})\right]}{\sqrt{\hat m^2-1}}\,,
\label{eq:kick}
\end{equation}
with $\hat P=2P/(3\sqrt{\Omega_\Lambda}H_0)$. An initial velocity $v_0$ imposed at an early time is the same solution but with $P=v_0$. We will measure the size of the kick represented by the dimensionless quantity $\kappa\equiv Pt_{\rm k}/\phi_{\rm i}=\hat Py_{\rm k}/\phi_{\rm i}$, which is the displacement, in units of $\phi_{\rm i}$, that it would give a massless field. Note that the velocity redshifts as $a^{-3}$, so the displacement is complete within a Hubble time of the kick. There are two regimes which we need to study.

\emph{Light field}, $m_\phi\lesssim{\rm few}\,H_0$. In this case a kick at $z_{\rm k}\gg1$ simply moves the field to $(1+\kappa)\phi_{\rm i}$, from where it later rolls as in model~1. If this happens before recombination, as for an initial velocity set in the early Universe, $\kappa$ can be absorbed into $\phi_{\rm i}$ and $R(z)$ is unchanged. In that case an initial velocity has no observable effect on the comparison of radio sources with the CMB. If it happens after recombination, the CMB sees the sum of the kick and the roll while radio sources at $z\ll z_{\rm k}$ see only the roll, and we find that 
\begin{equation}
R(z)=R_0(z)\,\frac{(1+\kappa)\left[f(y_0)-1\right]}{(1+\kappa)f(y_0)-1}\,,
\label{eq:Rkick}
\end{equation}
where $R_0$ is the ratio for model~1. A kick away from the minimum of the potential ($\kappa>0$) partly cancels the roll as seen by the CMB and gives $R>1$ (Fig.~\ref{fig:theory}b); $R$ diverges at $\kappa=1/f(y_0)-1$ ($0.26$ for $m_\phi=1.25H_0$), beyond which the radio and CMB rotations have opposite sign, whereas a kick towards the minimum ($\kappa<0$) reduces $R$. A radio rotation larger than that of the CMB is, therefore, possible with a light field, but only for a post-recombination kick with the correct sign and whose displacement is comparable to that of the subsequent roll.

\emph{Heavy field}, $m_\phi\gg H_0$. In this case the field oscillates at frequency $m_\phi$ and its amplitude falls $\propto 1/\sinh y\propto(1+z)^{3/2}$. Writing the amplitude today as $X_t\phi_{\rm i}$ and the phase today as $\psi_0$, so that $\phi(t_0)=X_t\phi_{\rm i}\sin\psi_0$, the rotation of a source at $z<z_{\rm k}$ is
\begin{equation}
\beta(z)\simeq\beta_0+A_1\left(\frac{1+z}{2}\right)^{3/2}\sin\left[m_\phi t(z)+\delta\right]\,,
\label{eq:osc}
\end{equation}
where $\beta_0=g\phi(t_0)/2$ is a constant, $A_1$ is the amplitude at $z=1$ and $\delta$ is a phase. For the impulsive kick, $X_t\simeq0.82\,|\kappa| H_0/m_\phi$, independent of $z_{\rm k}$ and normalizing to the CMB angle, $\beta_{\rm CMB}=(g\phi_{\rm i}/2)(X_t\sin\psi_0-1)$, gives
\begin{equation}
A_1=2^{3/2}\beta_{\rm CMB}\,\frac{X_t}{\left|X_t\sin\psi_0-1\right|}\,,
\qquad
\langle R\rangle\simeq\frac{X_t\sin\psi_0}{X_t\sin\psi_0-1}\,,
\label{eq:A1}
\end{equation}
where the second expression is the average over a redshift distribution that is  much wider than one oscillation. For $X_t\ll1$ this is model~1 where the CMB rotation comes from the decay of the initial displacement and $A_1$ and $\langle R\rangle$ are small. For $X_t\gg1$ the CMB rotation is simply the value of the oscillation today, $\langle R\rangle\rightarrow1$ and $A_1\geq2^{3/2}\beta_{\rm CMB}\simeq0.8^{\circ}$, with equality only if the field is at an extremum of its oscillation today. A heavy field whose kick accounts for the CMB signal must, therefore, rotate the polarization of sources at $z\sim1$ by at least $3\times$ the CMB angle, alternately in both senses. The phase $\psi_0\simeq m_\phi t_0\simeq0.95\,m_\phi/H_0\gg 1$  so it cannot be predicted (a one per cent change in $m_\phi$ or $t_0$ moves it by more than a radian) and we treat it as a free parameter.

\emph{Parameters.} The mass, as in model~1; the redshift of the kick, which matters only if $z_{\rm rec}>z_{\rm k}\gtrsim3$, that is after recombination and before most radio sources; and its size, $\kappa$, of either sign. For a light field the interesting range is $|\kappa|\lesssim1$, while for a heavy field the kick enters only through $X_t$, which can take any value, together with the phase $\psi_0$.

\subsubsection{Model 3: energy injection from dark matter}

\cite{Sirletti:2026pgv} considered a physical realization of a kicked heavy field, in which a small fraction of the dark matter energy density is transferred to that of an ALP with $10^{-31}\lesssim m_\phi\lesssim10^{-30}$\,eV ($m_\phi\simeq70$--$700\,H_0$) at $10\lesssim z\lesssim100$. The field is driven away from the minimum of its potential and it oscillates with large amplitude through the epoch of reionization, which suppresses the large-angle $E$-mode polarization of the CMB and allows a higher optical depth, $\tau\simeq0.08$--$0.10$~\citep{Namikawa:2025doa}, easing the tension between CMB and baryon acoustic oscillation measurements. These authors note that the model predicts large rotations at $z<10$ that can be tested with radio galaxies. The field equation is
\begin{equation}
\ddot\phi+3H\dot\phi+V_{,\phi}=\frac{H\xi\bar\rho_{\rm dm}}{\dot\phi}\,,\qquad V=m_\phi^2f_\phi^2\left[1-\cos(\phi/f_\phi)\right]\,,
\end{equation}
with a constant injection rate $\xi$ in a window of redshift. We have solved it for their choices, a window $50<z<60$ and $\phi_{\rm i}/f_\phi=0.01$. The dynamics depend on $\xi$ only through $\tilde\xi\equiv\xi\,\bar\rho_{{\rm dm},0}/\bar\rho_{\phi,{\rm i}}$, and we recover their critical value, above which the field leaves its initial potential well ($\tilde\xi_{\rm crit}=16.5$ for $m_\phi=10^{-30.5}$\,eV). At $z\lesssim5$ the solution is the damped oscillation of equation~(\ref{eq:osc}) (Fig.~\ref{fig:theory}c), with a period corresponding to $\Delta z\simeq 0.1$ at $z=1$ for $m_\phi=10^{-30.5}$\,eV. It is, therefore, described by equation~(\ref{eq:A1}), with $X_t$ a function of $m_\phi$ and $\tilde\xi$.

\emph{Parameters.} The mass, $10^{-31}$--$10^{-30}$\,eV, and the injection strength, $0<\tilde\xi<\tilde\xi_{\rm crit}$, where $\tilde\xi_{\rm crit}=103$, $16.5$ and $4.2$ for $m_\phi=10^{-31}$, $10^{-30.5}$ and $10^{-30}$\,eV. Over this range we find $0.2<X_t<14$, with $X_t\gtrsim1$ for $\tilde\xi\gtrsim0.7\,\tilde\xi_{\rm crit}$ at all masses: the oscillation today is comparable to or larger than the initial displacement, so the phase $\psi_0$ matters. 


\begin{table*}
\caption{The three models. In each case the overall amplitude, $g\phi_{\rm i}$, is fixed by $\beta_{\rm CMB}$.}
\label{tab:models}
\begin{tabular}{p{28mm}p{52mm}p{38mm}p{44mm}} \hline
Model & Parameters and ranges & Rotation of radio sources & How it is tested \\ \hline
1. Rolling field & $m_\phi$: $H_0$ to $2\times10^4H_0$ ($10^{-33}$ to $3\times10^{-29}$\,eV) & $-0.3\lesssim R<1$; same sign as CMB, with $R\simeq0.75$ at $z=1$, for $m_\phi\lesssim3H_0$; $\simeq0$ for $m_\phi\gtrsim10H_0$ & $\mu_\beta$ against $\beta_{\rm CMB}$; slow variation with redshift \\
2. Kicked field, light & $m_\phi\lesssim{\rm few}\,H_0$; kick size $|\kappa|\lesssim1$; kick redshift $3\lesssim z_{\rm k}<z_{\rm rec}$ & Any $R$, including $R>1$ and $R<0$ & As model 1 \\
2. Kicked field, heavy & $m_\phi\gg H_0$; amplitude today $X_t$ (any value); phase today $\psi_0$ (free) & 
Oscillation in redshift, $A_1\geq0.8^{\circ}$ if $X_t\gg1$; $\langle R\rangle\simeq0$ for $X_t\ll1$, $\simeq1$ for $X_t\gg1$; can be negative or exceed 1 for $X_t\sim1$ & Oscillation of $\beta_R$ with redshift (needs redshifts); $\mu_\beta$ \\
3. Energy injection & $m_\phi$: $10^{-31}$ to $10^{-30}$\,eV; $0<\tilde\xi<\tilde\xi_{\rm crit}$ ($\tilde\xi_{\rm crit}=4$ to $100$); window $50<z<60$; $\phi_{\rm i}/f_\phi=0.01$ & As heavy kicked field, with $0.2<X_t<14$ & As heavy kicked field \\ \hline
\end{tabular}
\end{table*}

\begin{figure*}
\includegraphics[width=\textwidth]{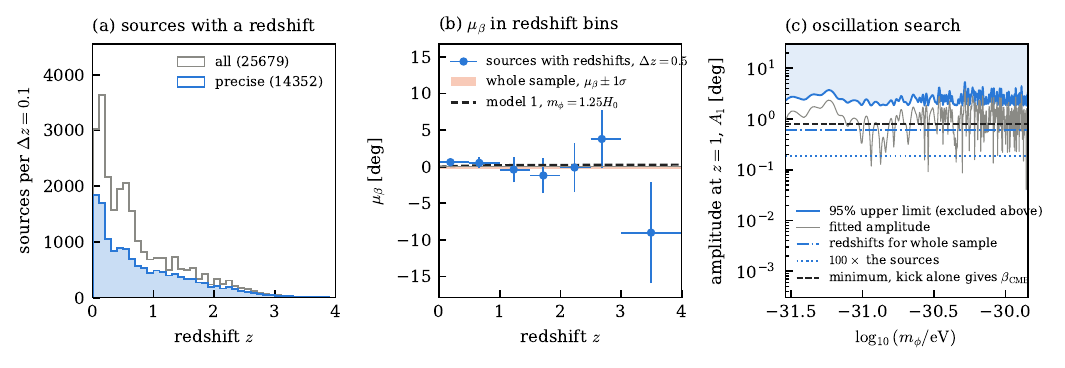}
\caption{(a) Redshift distribution of the SPICE-RACS sources (polarized signal-to-noise $>7$) with a redshift from Milliquas, SIMBAD or NED: all (grey) and the precise subset used for the oscillation search (blue). (b) $\mu_\beta$ in bins of $\Delta z=0.5$ for the sources with redshifts, compared with the value for the whole sample (orange band) and the prediction of model~1 for $m_\phi=1.25H_0$ (dashed). (c) Amplitude at $z=1$ of an oscillation of the form of equation~(\ref{eq:osc}), as a function of mass, from the 14\,352 sources with precise redshifts: fitted amplitude (grey) and 95 per cent upper limit (blue; shaded region excluded). Horizontal lines show the limit expected for 100 times as many sources with the present fraction of redshifts (dotted), and the minimum amplitude for which a kicked field alone accounts for the CMB rotation (dashed; $A_1=2^{3/2}\beta_{\rm CMB}$), which is also the limit expected with redshifts for the whole of the present sample.}
\label{fig:data}
\end{figure*}

\begin{figure*}
\includegraphics[width=\textwidth]{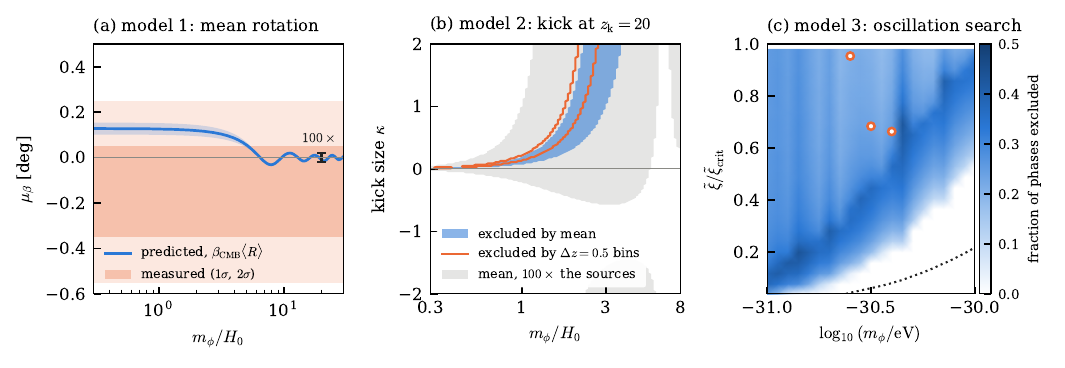}
\caption{Constraints on the models. (a) Model 1: the mean rotation predicted for the whole sample, $\beta_{\rm CMB}\langle R\rangle$, as a function of mass (solid blue line, with the uncertainty in $\beta_{\rm CMB}$), compared with the measured $\mu_\beta$ (orange bands, $1\sigma$ and $2\sigma$). The error bar shows the uncertainty for 100 times as many sources. (b) Model 2, light field, for a kick of size $\kappa$ at $z_{\rm k}=20$: regions excluded at 95 per cent confidence by the mean of the whole sample (blue) and by the redshift bins (between the orange lines), and the region that would be excluded by the mean of a sample 100 times larger if no rotation were seen (grey). (c) Model 3: fraction of present-day phases $\psi_0$ excluded by the oscillation search, as a function of mass and injection strength. Above the dotted line all phases would be excluded with 100 times as many sources. Circles mark the three examples of \protect\cite{Sirletti:2026pgv}.}
\label{fig:constraints}
\end{figure*}

\subsection{Implications of the radio measurements}
\label{sec:implications}

We now ask what the measurements of Section~3 imply for these models. Throughout we take $\beta_{\rm CMB}=(0.277\pm0.057)^{\circ}$ \citep{Eskilt:2026imm} and we set aside the uncertainty in the absolute angle calibration of the radio survey and, therefore, this is a caveat that  applies to every statement below that uses a mean angle. With the sign convention of Section~1, a rotation in a given sense has the same sign in $\beta_{\rm CMB}$ and in $\mu_\beta$, so a model with $R>0$ predicts a positive $\mu_\beta$.

\subsubsection{Data}

We use two sets of sources. The first is the whole SPICE-RACS sample with polarized signal-to-noise $>7$ (251\,806 components in 136\,191 sources), for which $\mu_\beta=-0.15^{\circ}\pm0.20^{\circ}$. The second is the subset with a known redshift, which we take from three catalogues, in order of preference. A source is given a Milliquas redshift \citep{2023OJAp....6E..49F} if any of its components lies within $30^{\prime\prime}$ of a catalogued object (10\,517 sources, median $z=1.13$). Otherwise it is given a redshift from the SIMBAD database \citep{Wenger_2000} in the same way, using only objects classed as active nuclei or galaxies, and taking the nearest active nucleus to one of the source components, if there is one, and otherwise the nearest galaxy (7876 sources, median $z=0.24$). Otherwise it is given a NASA-IPAC Extragalactic Database (NED) redshift, after removing objects classed as stars, clusters or groups, with multiple objects reduced to one per source: the highest redshift if absorption-line systems are listed, otherwise the nearest object from a radio catalogue, otherwise the nearest object (7286 sources, median $z=0.34$). In SIMBAD and NED we keep $0.005<z<5$. The result is 55\,890 components in 25\,679 sources, 19 per cent of the sample (Fig.~\ref{fig:data}a; median $z=0.52$). For the oscillation search below, which needs accurate redshifts, we define a precise subset of 14\,352 sources (33\,175 components): Milliquas spectroscopic redshifts (7910 sources), SIMBAD redshifts that agree with NED to $0.005(1+z)$ (5150), and SIMBAD redshifts of active nuclei within $10^{\prime\prime}$ of a radio component (1292). For the sources with redshifts $\mu_\beta=+0.50^{\circ}\pm0.36^{\circ}$, consistent with the whole sample. 
 
When comparing to the mean rotation, we need the average of $R$ to which $\mu_\beta$ responds. The components do not contribute equally: a small rotation $\delta_i$ of each component moves the four-fold mean by $\sum_iw_i\mathcal{A}_i\delta_i/\sum_iw_i\mathcal{A}_i$, where $w_i$ is the weight of component $i$ ($w_i=1$ for the unweighted $\mu_\beta$) and $\mathcal{A}_i\equiv\langle\cos4(\beta_{R,i}-\mu_\beta)\rangle$ is the strength of the alignment between structure and polarization for sources of that fractional polarization, signal-to-noise and redshift. We therefore define
\begin{equation}
\langle R\rangle\equiv\frac{\sum_iw_i\mathcal{A}_iR(z_i)}{\sum_iw_i\mathcal{A}_i}\,,
\label{eq:Rmean}
\end{equation}
where the sum is over the components with a redshift. This is smaller than the plain mean over sources, because the quasars at high redshift are less well aligned: sources at $z>1$ are 28 per cent of those with redshifts but carry 14 per cent of the response. For a light field $\langle R\rangle=0.45$ ($0.42$ for the weighted $\mu_\beta$), against $0.55$ for the plain mean. As a check, we rotated the components with redshifts by $\beta_{\rm CMB}R(z_i)$, and their four-fold mean moved by $(0.46\pm0.01)\,\beta_{\rm CMB}$. We assume that the sources without redshifts have the same distribution as those with one. 

For each model we fit a scale $s$ multiplying its prediction, with $s=1$ the model and $s=0$ no rotation, and regard the model as excluded at 95 per cent confidence if $|\hat s-1|>1.96\,(\sigma_s^2+\sigma_{\rm CMB}^2/\beta_{\rm CMB}^2)^{1/2}$, which includes the uncertainty in $\beta_{\rm CMB}$. We do this in three ways, which use progressively more of the information in the redshifts.

\subsubsection{The mean rotation of the whole sample}

The simplest comparison uses the single number $\mu_\beta$ and the prediction $\beta_{\rm CMB}\langle R\rangle$. This is the only test that can use the sources without redshifts, and it relies on the absolute calibration.

\begin{itemize}
\item \emph{Model 1.} $\langle R\rangle=0.45$, $0.41$, $0.33$, $0.02$ and $0.03$ for $m_\phi/H_0=1.25$, $2.5$, $3.8$, $6.3$ and $12.5$ (Fig.~\ref{fig:constraints}a). A light field therefore predicts $\mu_\beta=0.12^{\circ}\pm0.03^{\circ}$, against the measured $-0.15^{\circ}\pm0.20^{\circ}$: a difference of $1.4\sigma$ ($0.2\sigma$ for the weighted $\mu_\beta$). Equivalently, the measured ratio is $\mu_\beta/\beta_{\rm CMB}=-0.5\pm0.7$. No mass is excluded: the measurement does not yet distinguish a light field, which predicts $\langle R\rangle\simeq0.45$, from a heavy one, which predicts zero.
\item \emph{Model 2, light field.} The measurement excludes kicks away from the minimum that are large enough to give $\langle R\rangle\gtrsim0.9$ (Fig.~\ref{fig:constraints}b): for a kick at $z_{\rm k}=20$, $0.12<\kappa<0.33$ for $m_\phi=1.25H_0$ and $\kappa>0.60$ for $m_\phi=2.5H_0$. Kicks towards the minimum, and all kicks for $m_\phi\gtrsim4H_0$, are allowed. For $0.262<\kappa<0.265$, around the divergence of $R$, the predicted rotations are tens of degrees, outside the linear range of the four-fold mean, but the exact shift of the mean is also inconsistent with the measurement there.

The result is insensitive to $z_{\rm k}$ for $z_{\rm k}\gtrsim10$. With the weighted $\mu_\beta$ the threshold is $\langle R\rangle\gtrsim1.6$ ($0.19<\kappa<0.44$ for $m_\phi=1.25H_0$ and $\kappa>1.06$ for $m_\phi=2.5H_0$). In other words, the data already disfavour the part of parameter space in which the radio rotation is at least as large as that of the CMB (unweighted) or 1.6 times as large (weighted).
\item \emph{Model 2, heavy field, and model 3.} From equation~(\ref{eq:A1}), the prediction depends on the phase today; for $X_t\gg1$ it tends to $\beta_{\rm CMB}$, which differs from the measured value by $2.1\sigma$ ($1.1\sigma$ for the weighted $\mu_\beta$). Averaged over the parameter plane of model~3, 30 per cent of phases are excluded, but no point is excluded for all phases.
\end{itemize}

\subsubsection{Rotation in redshift bins}

For the 25\,679 sources with redshifts we measure $\mu_\beta$ in bins of $\Delta z=0.5$ (Table~\ref{tab:bins}, Fig.~\ref{fig:data}b); approximate redshifts are adequate for this. The values are consistent with each other ($\chi^2=3.5$ for 6 degrees of freedom about their weighted mean) and with zero ($\chi^2=5.4$ for 7 bins). We compare them with the model averaged over the sources in each bin.

\begin{itemize}
\item \emph{Models 1 and 2, light field.} The bins contain 19 per cent of the sources and add little to the mean of the whole sample: for a light field $\hat s=2.6\pm2.8$, against $-1.2\pm1.6$ from the mean. They exclude a strip of the kick plane around the divergence of $R$ ($0.23<\kappa<0.38$ for $m_\phi=1.25H_0$), most of which the mean already excludes (orange lines in Fig.~\ref{fig:constraints}b).
\item \emph{Heavy fields and model 3.} Bins of this width average over several oscillations for $m_\phi\gtrsim100H_0$ and so have no sensitivity beyond that of the mean.
\end{itemize}

\begin{table}
\caption{$\mu_\beta$ in redshift bins for the sources with a Milliquas, SIMBAD or NED redshift.}
\label{tab:bins}
\begin{tabular}{ccc} \hline
Redshift & Sources & $\mu_\beta/^{\circ}$ \\ \hline
0.0--0.5 & 12\,350 & $+0.6\pm0.4$ \\
0.5--1.0 & 6137 & $+0.5\pm0.7$ \\
1.0--1.5 & 3171 & $-0.4\pm1.8$ \\
1.5--2.0 & 2039 & $-1.2\pm2.4$ \\
2.0--2.5 & 1269 & $-0.1\pm3.4$ \\
2.5--3.0 & 481 & $+3.8\pm4.0$ \\
$>3.0$ & 232 & $-9.0\pm6.9$ \\ \hline
\end{tabular}
\end{table}

\subsubsection{A matched filter for the redshift dependence}

The most sensitive use of the redshifts is to fit the predicted $\beta(z)$ to the individual sources. For a small rotation $\delta(z)$, each component provides an unbiased, if noisy, estimate of it: with $q_i\equiv\exp[4i(\beta_i-\bar\beta)]$, where $\bar\beta$ is the sample mean, $\langle{\rm Im}\,q_i\rangle=4\mathcal{A}_i\,\delta(z_i)$, where $\mathcal{A}_i$ is the alignment strength defined above. We fit
\begin{equation}
\delta(z)=c+s\,T(z)
\end{equation}
by weighted least squares, where $T$ is the model and $c$ is a free constant, which makes the result independent of the absolute angle calibration. Components of one source are treated as a single measurement, and the uncertainties are derived from the scatter between sources. We use only the 14\,352 sources with precise redshifts.

\begin{itemize}
\item \emph{Models 1 and 2, light field.} The signature is the slow rise of $R(z)$ from $0.4$ at $z=0.3$ to $0.9$ at $z=2$. We find $\hat s=-2.4\pm6.4$ for $m_\phi=1.25H_0$: there is no sensitivity yet, because the predicted change across the sample is only $\simeq0.1^{\circ}$.
\item \emph{Model 2, heavy field.} We fit equation~(\ref{eq:osc}), with free amplitude and phase, at 981 masses in the range $10^{-31.5}<m_\phi<10^{-29.8}$\,eV ($20<m_\phi/H_0<1000$). The largest excess is $A_1=3.9^{\circ}\pm0.9^{\circ}$ at $m_\phi=10^{-30.28}$\,eV ($361H_0$), with a probability of 0.05 of arising by chance somewhere in the mass range, estimated by shuffling redshifts between sources. This does not allow for the several definitions of the redshift sample that we examined. 

The excess has a similar amplitude in the quasars with Milliquas spectroscopic redshifts ($3.6^{\circ}\pm1.1^{\circ}$) and in the remaining sources ($3.4^{\circ}\pm1.5^{\circ}$), and it remains when a separate constant is fitted to each of 72 regions of sky, so it is not produced by position-dependent calibration offsets. Even so, we do not regard it as a detection.  Its significance is marginal, and it is not uniform over the sky, as the effect of a homogeneous field must be. The amplitude is $8.3^{\circ}\pm1.7^{\circ}$ for the 3188 sources at $-30^{\circ}<\delta<0^{\circ}$ and $1.8^{\circ}\pm1.1^{\circ}$ for the 9165 sources at $\delta>0^{\circ}$. The 95 per cent upper limit is $A_1<2.5^{\circ}$ (median over mass; range $1.8^{\circ}$--$5.3^{\circ}$, the weakest limit being at the mass of the excess; Fig.~\ref{fig:data}c) which is a factor of three above the minimum. The limit at each mass is the 95th percentile of the posterior probability of the true amplitude, given the fitted amplitude and its uncertainty, with a uniform prior. From equation~(\ref{eq:A1}), it excludes a kick-dominated field ($X_t\gg1$) only if the field today is within $\simeq18^{\circ}$ in phase of a zero of its oscillation. 

\item \emph{Model 3.} For each mass and $\tilde\xi$ we calculate the fraction of phases $\psi_0$ for which $A_1$ would exceed the median limit within 0.025\,decades of that mass (Fig.~\ref{fig:constraints}c). It is zero for weak injection ($X_t<0.5$), about 0.25 where $X_t\gg1$, and up to 0.44 (0.40 when averaged over the uncertainty in $\beta_{\rm CMB}$) in a band where $1\lesssim X_t\lesssim2$, in which the normalization to $\beta_{\rm CMB}$ makes the oscillation large for many phases; the average over the plane is 0.21. No part of the plane is excluded for all phases.

In the normalization of \cite{Sirletti:2026pgv},  $|g\phi_{\rm i}/2|=\beta_{\rm CMB}$, fitting their three example solutions with the phase fixed gives $\hat s=0.19\pm0.24$ for $m_\phi=10^{-30.6}$\,eV, $\tilde\xi=22$, which is disfavoured at $2.6\sigma$ when the uncertainty in $\beta_{\rm CMB}$ is included ($2.0\sigma$ if the solution is instead normalized to give $\beta_{\rm CMB}$ at recombination), and $\hat s=0.76\pm0.58$ and $0.45\pm0.69$ for $(10^{-30.5}\,{\rm eV},11.3)$ and $(10^{-30.4}\,{\rm eV},8)$, which are not constrained.

\end{itemize}

We have verified the oscillation search by adding oscillations of known mass, amplitude and phase to the measured angles and repeating the whole analysis blind, including the measurement of $\mathcal{A}_i$. The fitted amplitude responds to the injected one with a gain of $1.05\pm0.04$ for $A_1\leq2.5^{\circ}$ (1.07 at $6^{\circ}$) and no phase error, provided that $\mathcal{A}_i$ is measured from the redshift sample itself: the quasars are less well aligned than the whole sample, by a factor 0.8, whereas the galaxies are as well aligned as the average. Injected signals with $A_1=6^{\circ}$ are always recovered at the correct mass as the most significant peak ($\chi^2=33$--$59$ against a 95 per cent threshold of 17.5), and those with $A_1=4^{\circ}$ in five cases of eight; the others interfere destructively with the noise at that mass and fall below the existing excess. The much larger oscillations that the normalization to $\beta_{\rm CMB}$ predicts for some phases of model~3 are also recovered ($\chi^2>26$ for $A_1$ up to $60^{\circ}$); beyond that the alignment of the sample would be largely erased.

A source with a wrong redshift contributes noise but no signal, so the limits on $A_1$ should be divided by the fraction of redshifts that are correct. We estimate that fewer than 5 per cent of the redshifts in the precise subset are wrong: the SIMBAD redshifts differ from Milliquas spectroscopic ones in 4 per cent of the sources that have both, and chance alignments within $10^{\prime\prime}$ are about 1 per cent.

The limits from the matched filter are weak for two reasons, neither of which is the method. Only 11 per cent of the sources have a precise redshift; and the alignment is loose, so that a single source constrains the rotation to no better than $\simeq70^{\circ}$, whichever way it is used (the uncertainty of $0.20^{\circ}$ on the mean of 136\,191 sources corresponds to the same figure).

\subsubsection{Prospects}

Future surveys will increase the number of polarized sources, hopefully, by a large factor. If the sources have the same alignment and redshift distribution as those used here, all uncertainties scale as the inverse square root of the number of sources.  Below we discuss the possible implications for a sample that is $100\times$ larger.

\begin{itemize}
\item The uncertainty on the mean will fall to $0.02^{\circ}$. The light-field prediction of model~1, $\mu_\beta\simeq0.12^{\circ}$, would be detected or excluded at $\sim4\sigma$ for $m_\phi\lesssim3H_0$, falling to $2\sigma$ at $5H_0$ and $1\sigma$ at $6H_0$ as the predicted rotation decreases. One would then be limited by the uncertainty in $\beta_{\rm CMB}$, if it is not improved, and, more seriously, by the absolute calibration, which would have to be known to $\simeq0.05^{\circ}$. Most of the kick plane of model~2 in which the kick changes the radio rotation would be constrained (grey region in Fig.~\ref{fig:constraints}b).
\item If the same fraction of sources have precise redshifts, the uncertainty on the amplitude of an oscillation  would be expected to fall to $0.09^{\circ}$ (expected 95 per cent limit $0.24^{\circ}$; dotted line in Fig.~\ref{fig:data}c). The present minimum of $A_1$ would be detected at $8\sigma$, and a heavy kicked field would be excluded for all phases if $X_t>0.44$, which is 94 per cent of the plane of model~3 (dotted line in Fig.~\ref{fig:constraints}c). This test would need no absolute calibration since it differences measurements as a function of redshift.
\item The slow redshift dependence of a light field might be at the edge of detection ($\sigma_s=0.6$), and would definitely be detectable if redshifts were available for all the sources ($\sigma_s=0.2$).
\end{itemize}

Much of this gain is available without new radio data. Redshifts for all of the present sample would reduce the uncertainty on $A_1$ to $0.30^{\circ}$ and the expected 95 per cent limit to $0.78^{\circ}$, which is the minimum of $A_1$ (dashed line in Fig.~\ref{fig:data}c). The minimum would be reached at $2.6\sigma$, and the average fraction of phases excluded in the plane of model~3 would rise from 0.21 to 0.56, although no point would be excluded for all phases.

\section{Summary and future prospects}

 We have investigated  statistical approaches for constraining CB using jet-powered radio sources, a method that is completely independent from that using the polarization of the CMB. We find that there is a strong correlation between the measures of the structural position angle and the polarization position angle that exists over a wide range of frequencies and resolutions. From the point of view of this correlation, there appear to be three broad populations of components in sources: one which corresponds to a Standard Cross (+) where the polarization $E$-vector is perpendicular to the jet axis; another where the polarization is parallel to jet, but perpendicular to structure within the lobes which we describe as Standard Tracks (=); finally there is a population where there is no correlation either for astrophysical or observational reasons. We have used the first two populations to constrain parity violating propagation effects such as CB between the source and the observer, while this latter acts as a symmetric background which acts as a source of noise. We identify the correlation between structural position angle and polarization angle using various combinations of publicly available data. We show that the correlations are improved and the background is reduced by including restrictions on the data such as by using only those sources with high signal-to-noise detections of the polarization or polarization fraction. 
Though the correlations exist in the  RFC, CLASS, NVSS, FIRST and SPICE-RACS surveys, and hold for a wide range of source angular sizes, the best constraint comes from the SPICE-RACS survey. Here, we find for SPICE-RACS a best value for the peak in $\beta_R$ of $(-0.15\pm 0.20)^{\circ}$.  This is our headline result. We note that the statistical uncertainty we obtain is smaller than that reported by Brüggen et al. (2026), despite the greater depth of the POSSUM observations used in their analysis. There are several possible reasons for this. SPICE-RACS DR2 covers approximately 87.5\% of the sky, whereas the POSSUM precursor catalogue used by Brüggen et al. covers approximately 20\%. In addition, their analysis is restricted to morphologically selected two-component sources, with significant polarization detections in both components and a minimum component separation. Our approach instead uses the polarization measurements of individual components associated with a much wider range of source morphologies. Although our selection results in a larger fraction of sources contributing to the unaligned background, the substantially increased number of measurements more than compensates for this loss of statistical information per component. Differences in the fitting procedures may also contribute to the difference in the estimated uncertainties.
The correlations do not just hold for SPICE-RACS. The RFC/CLASS combination of BJB yields a best constraint for $\mu_\beta$ of $(0.6\pm 0.6)^{\circ}$. In the NVSS, after correcting for Faraday rotation, we obtain errors in $\mu_\beta$ of between 0.5$^{\circ}$ and 1$^{\circ}$, although the value is sensitive to how the declination-dependent systematic bias is removed.
The absolute value that we find for $\mu_\beta$ is subject to the possibility of a global uncertainty of order 1$^{\circ}$ from the calibration  to the assumed PPAs for sources like 3C286 which are in turn referred back to observations of Mars \citep{2013ApJS..206...16P}.  Our results which consistently give a value of $\mu_\beta$ around zero suggest that, in the absence of an unlikely coincidence, the absolute measurement uncertainties in the quoted PPAs are significantly lower than often quoted. Even so the absolute value for $\mu_\beta$ that we quote should be treated with some caution. In order to confidently say that the results do or do not support the CMB birefringence method, one of two additional results is required. First, the need for better absolute PPA calibration could be avoided if a dependence on redshift of the peak in $\beta_R$ could be detected; this is because different physical models for CB predict that the magnitude of the effect varies in different ways with redshift. Second, the absolute PPA calibration could be improved by refining the value for the PPA of Mars, or using an alternative means of extremely accurate absolute PPA calibration.

We have argued that the best way to compare the radio and CMB measurements is via models since they are sensitive to different redshift ranges. We do this by predicting the value of $\beta_{\rm R}$ given $\beta_{\rm CMB}$. The simplest test is for models with $m\sim H_0$, for which our measurement of $\mu_\beta$ is comparable to the predicted values meaning that we are close to the possibility of a  ruling out these models - something that would definitely be possible with $\sim 10\times$ as many sources. For $m_\phi\gg H_0$ one requires knowledge of the redshift distribution. We were able to significantly constrain the amplitude of kicks in the range $3\lesssim z_k\lesssim 10^3$. Finally we performed a matched filter analysis for energy injection models which yields one candidate with a significance $\sim 95\%$. This is probably too weak to claim a detection but it illustrates what might be possible with more sources and redshifts.

The random error we find on $\mu_\beta$ is now within a factor 3 from that quoted for the CMB measurements. New surveys, for example the full POSSUM survey which will be several times more sensitive than SPICE-RACS, and thus greatly improve the random errors by detecting many more polarized sources, will mean that a direct detection at the level of the claimed CMB value will become feasible. SKA should do even better, again presuming that accurate absolute PPA calibration was available. 

The other issue for testing actual models is the present lack of redshifts for the majority of target radio sources. Spectroscopic redshifts are ideal but photometric ones will suffice. With a combination of Euclid, Roman and Rubin the situation will improve greatly.
At the moment knowledge of the individual radio source morphologies appears not to have been useful for our investigations but in the near future LoTSS-HR, MeerKat, and ultimately SKA, will provide more detailed structural information which will enable unsuitable sources to be eliminated from the analysis thus reducing the contaminating background.

\section*{Acknowledgements}

This scientific work uses data obtained from Inyarrimanha Ilgari Bundara / the CSIRO Murchison Radio-astronomy Observatory. We acknowledge the Wajarri Yamaji People as the Traditional Owners and native title holders of the Observatory site. The Australian SKA Pathfinder (ASKAP) is part of the Australia Telescope National Facility (ror.org) which is managed by Australia’s national science agency, CSIRO. Operation of ASKAP is funded by the Australian Government with support from the National Collaborative Research Infrastructure Strategy (NCRIS). ASKAP uses the resources of the Pawsey Supercomputing Research Centre. Establishment of ASKAP, Inyarrimanha Ilgari Bundara, the CSIRO Murchison Radio-astronomy Observatory and the Pawsey Supercomputing Research Centre are initiatives of the Australian Government, with support from the Government of Western Australia and the Science and Industry Endowment Fund. This paper includes archived data obtained through the CSIRO ASKAP Science Data Archive, CASDA (https://data.csiro.au), and the CSIRO Data Access Portal (DAP). SPICE-RACS is a joint project of the ASKAP POSSUM survey and the ASKAP Observatory. This research has used data from the NVSS and FIRST surveys, which were conducted at the Karl Jansky Very Large Array of the US National Radio Astronomy Observatory, which is a facility of the National Science Foundation operated under cooperative agreement by Associated Universities Inc. This research has made use of the NASA/IPAC Extragalactic Database (NED), which is funded by the National Aeronautics and Space Administration under Award Number 80NSSC21M0037, and operated by the California Institute of Technology. We have benefited from the use of AI tools in the form of Claude-Fable and ChatGPT. All analyses were either done by the authors in the first place, or checked by them.

\section*{Data availability}

All raw catalogue data are available from the respective archives, and in particular the SPICE-RACS DR2 may be accessed through links in \cite{2026PASA...43...89T}.

\bibliographystyle{mnras}
\bibliography{refs.bib}

\label{lastpage}
\end{document}